\documentclass[10]{nature}
\usepackage{subcaption}
\usepackage{float}
\usepackage{graphicx} 
\usepackage{amsmath,xcolor,colortbl,multirow}
\usepackage{amssymb,soul,color}
\usepackage[left]{lineno}
\usepackage[version=3]{mhchem}
\usepackage{comment}
\usepackage{hhline}
\usepackage{fancyhdr}
\DeclareUnicodeCharacter{0301}{}
\DeclareUnicodeCharacter{2212}{}
\DeclareUnicodeCharacter{2032}{}
\usepackage{parskip} 
\usepackage{textcomp}
\usepackage[utf8]{inputenc}
\usepackage{xr}
\usepackage{cleveref} 
\usepackage{diagbox}
\providecommand{\keywords}[1]{\textbf{Keywords: } #1} 

\begin{document}
\title{From Octahedra to Tetrahedra: Navigating the Phase Space of ABI$_4$ Iodides Toward an Ultrathin CuBiI$_4$ Absorber}
\author{Christos Tyrpenou~$^{\dagger}$, Mikaël Kepenekian~$^{\dagger}$, George Volonakis~$^{\dagger,*}$}

\maketitle
\vspace{2cm}

\begin{affiliations}
\item ${\dagger}$ Univ Rennes, ENSCR, CNRS, ISCR (Institut des Sciences   Chimiques de Rennes), UMR 6226, 35000 Rennes, France

Email Address: yorgos.volonakis@univ-rennes.fr \newline
\date{\today}

\end{affiliations}

\begin{abstract}
Cation disorder in ternary metal halides complicates the determination of their crystal structures and obscures the relationship between composition, coordination chemistry, and optoelectronic properties. Here, we explore the configurational phase space of lead-free AB$\mathrm{I}_4$ double iodide salts (A = Ag, Cu; B = Bi, Sb, In) through high-throughput first-principles calculations and diffraction-based classification of 80 crystal structure prototypes. Coordination preferences follow composition: Ag-based Bi and Sb compounds favor octahedral environments, their Cu-based counterparts adopt spinel-type configurations, and In-based compounds stabilize tetrahedral frameworks. Only the In-based compounds are predicted to be stable with respect to their binary precursors, the Bi and Sb compounds lying marginally above them, and none of the predicted lowest-energy polymorphs has been observed experimentally. The $ns^2$ lone pairs of Bi and Sb promote strong optical absorption, while theoretical indoor photovoltaic efficiencies are limited by band gaps near 2~eV, optical selection rules, and recombination losses. CuBi$\mathrm{I}_4$ is a notable exception: its efficiency saturates at an absorber thickness of about 200~nm and exceeds that of Cs$_2$AgBi$_2$I$_9$ below about 350~nm, making it a candidate thin-film indoor absorber.
\end{abstract}

\vspace{2cm}


\clearpage

\section{Introduction}
Lead-halide perovskites have revolutionized the field of emerging photovoltaics, exhibiting remarkable optoelectronic properties~\cite{fabini2020,Labrecht2013}, but concerns about their toxicity~\cite{Needleman2004,Pecunia2021,Pecunia2025,Zhang2023} and long-term stability have motivated the exploration of alternative materials~\cite{Volonakis2016,Ke2019,Vivo2025,Pecunia2020,lamminen2025,Giustino2016}. In this context, a broad family of perovskite-inspired materials (PIMs) has emerged, aiming to reproduce their favorable electronic structure while improving chemical robustness and environmental compatibility. To date, no alternative material has matched the solar-energy conversion performance of Pb-based perovskites under solar illumination; nevertheless, several families have shown promise under low-light conditions, making them attractive candidates for indoor photovoltaic applications, particularly for powering Internet of Things (IoT) devices~\cite{lamminen2025,Vivo2025}. Among these, compounds obtained by heterovalent cation substitution in the lead halide salt, in which two Pb$^{2+}$ ions are replaced by a monovalent A$^{+}$ and a trivalent B$^{3+}$ cation to preserve charge neutrality, have received particular attention because they enable the development of ABX$_4$-type structures incorporating less toxic elements such as Bi$^{3+}$ and Sb$^{3+}$, which also share the $ns^2$ lone-pair electronic configuration associated with the favorable optoelectronic properties of Pb- and Sn-based absorbers.

Such heterovalent substitution leads to the broader A$_x$B$_y$X$_{x+3y}$ family of crystalline compounds. The first reports in the AgI-BiI$_3$ phase space came from Dzeranova et al.~\cite{Dzeranova1985} in 1985, who described the synthesis of AgBiI$_4$ and the silver-rich Ag$_3$BiI$_6$, without determining their precise stoichiometry. Oldag et al.~\cite{Oldag2005} subsequently showed that these two phases crystallize in the $Fd\overline{3}m$ and $R\overline{3}m$ space groups, respectively, and exhibit significant cationic disorder. A later study by Mashadieva et al.~\cite{Mashadieva2013} revisited the AgI-BiI$_3$ phase diagram and reinterpreted these compounds as intermediate phases, Ag$_2$BiI$_5$ and AgBi$_2$I$_7$. Later, Sansom et al.~\cite{Sansom2017b} revealed the coexistence of cubic defect-spinel and rhombohedral motifs in AgBiI$_4$ films and powders, while single-crystal growth yielded plate-like rhombohedral crystals, ultimately refining the structure in the $Fd\overline{3}m$ space group with Ag and Bi sharing the 16c Wyckoff position (occupancies 0.492 and 0.508, respectively) and I atoms at the 32e sites.
Although the electronic configuration and coordination behavior of Sb$^{3+}$ are similar to those of Bi$^{3+}$, silver-antimony halide compositions remain relatively underexplored. Recent investigations by Gray et al.~\cite{Gray2021} and Hooijer et al.~\cite{Bein2023} on AgSbI$_4$, and by Zhu et al.~\cite{Zhu2020} on AgSb$_2$I$_7$, have shown that these materials exhibit structural characteristics comparable to their bismuth-based counterparts: AgSb$_2$I$_7$ adopts an Ag-deficient cubic structure, whereas single crystals of AgSbI$_4$ typically crystallize in the CdCl$_2$-type rhombohedral structure comprising edge-sharing [AgI$_6$/SbI$_6$] octahedra.
Cu-based compounds are even less understood. CuBiI$_4$ was first reported by Fourcroy et al.~\cite{Fourcroy1991} as adopting a cubic defect-spinel structure analogous to AgBiI$_4$, later confirmed by Hu et al.~\cite{Hu2018} and Das et al.~\cite{Biswas2023}. In CuBiI$_4$, Bi occupies the 16c site with an occupancy of 1/2, and Cu is distributed primarily across the 8a, 48f, and 8b positions. However, Sansom et al.~\cite{Sansom2021} have questioned its ambient stability, showing that CuBiI$_4$ is metastable at room temperature and may decompose into CuI and BiI$_3$. Progress on Cu-Sb-I materials has been even more limited: a possible Cu$_3$SbI$_6$ phase was proposed by Jia and Ding~\cite{Jia2019} from X-ray diffraction (XRD) data, but its crystal structure remains unknown.

This lack of structural information reflects a broader challenge in ABI$_4$ double iodide salts, which have attracted significant interest as lead-free semiconductors for applications including neuromorphic computing~\cite{Kymakis2026,Xianmin2025}, photovoltaics~\cite{Turkevych2017,Turkevych2021,Moon2025}, and thermoelectric devices~\cite{Biswas2023}, as well as for their reported thermochromism~\cite{Gray2021}. Realizing their full potential requires reliable atomistic models, yet their structural complexity, in particular partial site occupancy, makes such models difficult to construct. Previous attempts using artificial intelligence~\cite{Khare2024,Barone2024,Tuttle2025}, evolutionary structure searches~\cite{Xiaoli2021}, random-alloy modeling~\cite{Biswas2023}, and symmetry-based approaches~\cite{Cucco2022} have produced only a limited set of energetically favorable configurations. In this work, we use the Materials Project~\cite{Jain2013} database to identify candidate structures whose coordination environments reflect those of experimentally observed ABX$_4$ phases and of the binary precursors, enabling a systematic exploration of the configurational phase space of Bi-, Sb-, and previously unexplored In-based ternary compounds. This strategy reveals several unique polymorphs that have not been reported previously. Notably, none of the lowest-energy phases predicted here has been observed experimentally to date, underscoring both the difficulty of reproducing experimentally reported structures and the complexity of the configurational landscape in these materials. Finally, we investigate the electronic and optical properties of the lowest-energy polymorphs and evaluate their potential as indoor photovoltaic absorbers using the spectroscopic limited maximum efficiency (SLME). The In-based compounds prove unsuitable for this application, and the Bi- and Sb-based compounds perform below other reported indoor absorbers, with the exception of CuBiI$_4$, whose efficiency saturates at a very small absorber thickness of about 200~nm.

\section{Results and Discussion}
\subsection{Screening}
\subsection{Materials Selection and Identification of Unique Polymorphs\\}

We consider all reported structures with a 1:1:4 stoichiometry from the Materials Project database, excluding compounds containing actinide or lanthanide elements. This initial screening yields 1,636 structures. We then filter the dataset further by retaining only compounds in which the A- and B-site atoms adopt octahedral (OC-6), tetrahedral (T-4), or mixed tetrahedral-octahedral (spinel-type) coordination environments. These criteria are designed to reflect the coordination environments observed in the experimentally proposed ABX$_4$ structures and in the corresponding binary iodide precursors, A$^+$I and B$^{3+}$I$_3$ (where A = Ag or Cu and B = Sb, Bi, or In), as depicted in Figure~S1. We then restrict the selection to materials that are both experimentally reported and thermodynamically stable, yielding a subset of 79 template crystal structures. For completeness, we also include the Wyckoff position-splitting model derived from our previous study on AgBiI$_4$~\cite{Cucco2022,Tyrpenou2026}, giving a final set of 80 template crystal structures (Table S3).

\begin{figure}[htbp]
\centering
\includegraphics[width=1.0\textwidth]{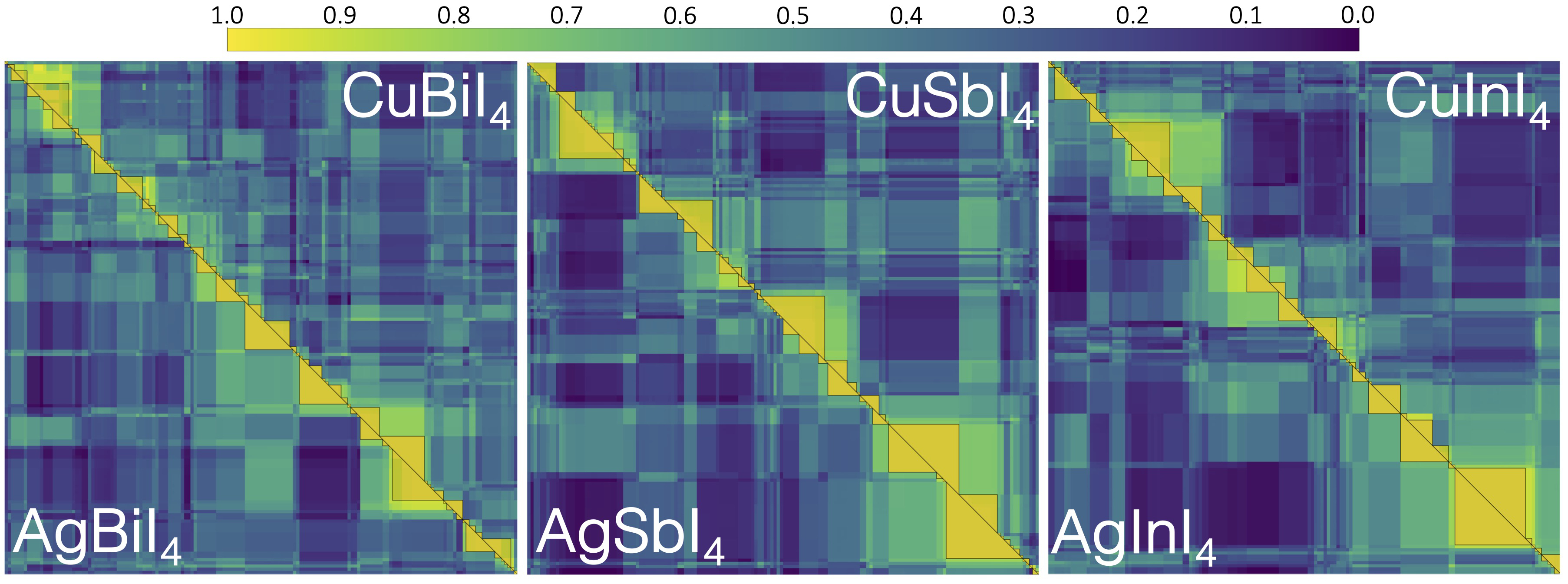}
\caption{XRD similarity pattern matrices computed using the Pearson correlation coefficient $R$ over the $2\theta$ range $10^\circ$-$180^\circ$, for all 160 polymorphs. The lower triangular part of these matrices corresponds to polymorphs with Ag at the A-site, while the upper triangular part corresponds to polymorphs with Cu at the A-site. The areas outlined in black near the main diagonal of each matrix correspond to the unique polymorphs identified using a similarity threshold value of R = 0.93.}
\label{fig:pattern}
\end{figure}

The structural similarity among the relaxed polymorphs was evaluated by comparing their calculated X-ray diffraction (XRD) patterns. The purpose of this analysis was to establish whether structures derived from different initial templates retained their structural distinctiveness after relaxation or converged toward similar crystal structures. The degree of similarity between pairs of XRD patterns was quantified using the Pearson correlation coefficient, $R$, as described in the Supporting Information (SI). To classify the entire set of relaxed polymorphs and identify which of them are unique for each ABX$_4$ composition, agglomerative hierarchical clustering was performed using the unweighted pair group method with arithmetic mean (UPGMA). The clustering procedure relied on a distance matrix defined as $d = 1 - R$, whereby smaller distance values indicate greater similarity between XRD patterns. The resulting hierarchical clustering was cut at a distance threshold of $t = 0.07$, corresponding to a correlation coefficient of $R \geq 0.93$. Each resulting cluster was associated with a unique polymorph, enabling the identification and enumeration of unique structural configurations for each $\mathrm{ABX_4}$ composition, independently of their energetic stability, as depicted in Figure~\ref{fig:pattern}. The detailed XRD patterns of the most stable polymorphs for each ABX$_4$ identified in this study, along with their corresponding similarity matrices, are presented in Figures~S2-S4. Following the identification of the unique polymorphs, we assess their chemical stability by calculating the formation energy with respect to the corresponding binary precursors, according to the formula $\Delta H = E_{\mathrm{ABX_4}} - \left( E_{\mathrm{AX}} + E_{\mathrm{BX_3}} \right)$. The resulting numbers of unique polymorphs and their formation energies are presented in Figure~\ref{fig:formNRG}a.

\subsection{Structural details\\}
\begin{figure}[htbp]
\centering
\includegraphics[width=1.0\textwidth]{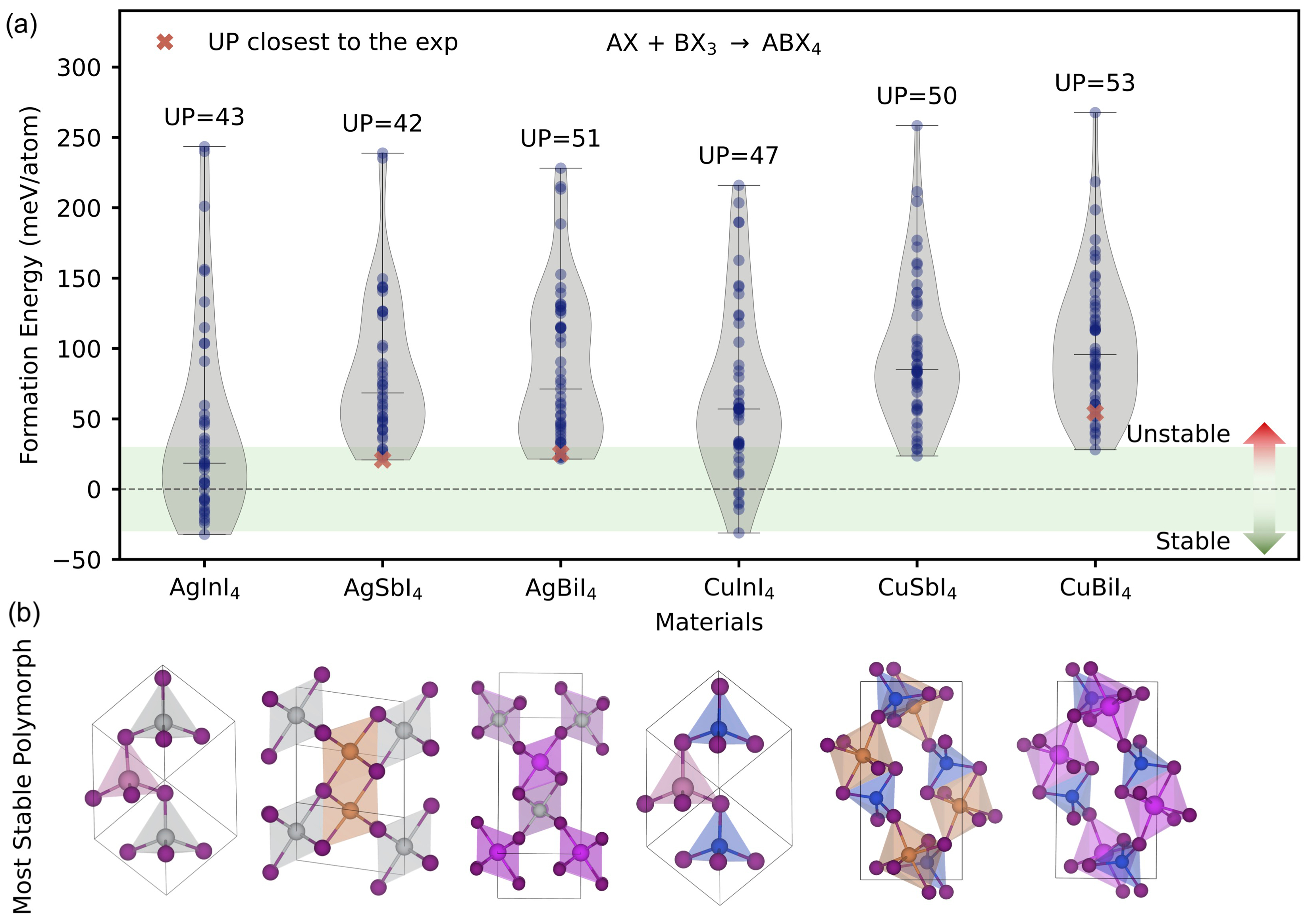}
\caption{a) Formation energies with respect to the binary precursors of the unique polymorphs (UP) identified for each family of ABX$_4$ materials after clustering based on UPGMA method, using a threshold of $t = 0.07$. Materials marked with “X” denote the polymorphs that show the closest agreement with the experimentally reported structures, based on the  Pearson correlation coefficient. b) Unit cell of the most stable polymorphs.}
\label{fig:formNRG}
\end{figure}

Starting from the In-based iodides, both compounds are predicted to be stable with respect to the corresponding salts, with formation energies of $-32$~meV/atom for AgInI$_4$ and $-31$~meV/atom for CuInI$_4$, as shown in Figure~\ref{fig:formNRG}a. Moreover, the most stable polymorphs of both In-based compounds share the same crystal structure, consisting of corner-sharing, undistorted tetrahedra (T-4) within the $I\overline{4}$ space group (Figures~S6 \& S7). These structures have also been reported computationally as stable configurations for AgInI$_4$ and CuInI$_4$ by Merchant \textit{et al.}~\cite{Merchant2023}, and Wang \textit{et al.}~\cite{Miguel2021}, respectively. Despite these predictions, neither compound has been synthesized to date. We also report some spinel phases for AgInI$_4$ that are less energetically favorable than the tetrahedrally or octahedrally coordinated polymorphs, as detailed in Figure~S7. 

For Sb-based compounds, the lowest-energy Cu- and Ag-containing phases lie slightly above the respective binary salts (by roughly 20-25~meV/atom) and are thus predicted to be marginally unstable with respect to decomposition, as shown in Figure~\ref{fig:formNRG}a. AgSbI$_4$ is predicted to adopt predominantly octahedrally coordinated structures, with both cation sites exhibiting significant distortion and average Ag–I and Sb–I bond lengths of 3.01~\AA{} and 3.02~\AA{}, respectively, as depicted in Figure~S6. Spinel-type structures are also energetically favorable, whereas tetrahedrally coordinated structures are unlikely to form, with formation energies exceeding 100 meV/atom, as shown in Figure~S7. In the absence of an experimentally resolved crystal structure for pure CuSbI$_4$, we explore its configurational phase space and find that the lowest-energy configurations preferentially adopt spinel-type coordination environments. In this case, the Cu site favors tetrahedral coordination, namely T-4 or seesaw (SS-4) environments, while the purely octahedral and tetrahedral polymorphs are more than 80 meV/atom higher in energy. Comparison with Cu$_{0.5}$Ag$_{0.5}$SbI$_4$, proposed by Hooijer et al.~\cite{Bein2023}, indicates that substitution of Ag ($\approx$1.15~\AA{} for six-fold coordination) by the significantly smaller Cu cation ($\approx$0.60~\AA{} for four-fold and 0.77~\AA{} for six-fold coordination) shifts the coordination environment preference at the A site from octahedral toward tetrahedral coordination. 

Finally, we consider the Bi-based family of materials, in which both the Cu- and Ag-based compounds are likewise predicted to lie marginally above their binary precursors (by roughly 20-30~meV/atom), like their Sb-based analogues (Figure~\ref{fig:formNRG}). For CuBiI$_4$, this prediction is consistent with the CuI–BiI$_3$ phase behavior reported in a previous study by Sansom et al.~\cite{Sansom2021}. In the case of AgBiI$_4$, the predicted secondary phases are likewise supported by the study of Mashadieva et al.~\cite{Mashadieva2013}. The most stable polymorph of AgBiI$_4$ consists of distorted AgI$_6$ and BiI$_6$ octahedra connected through a mixture of corner and edge sharing. These octahedra exhibit three sets of equivalent bonds, as shown in Figure~S6, with average Ag–I and Bi–I bond lengths of 3.01~\AA{} and 3.08~\AA{}, respectively. This finding is consistent with previous studies on this compound~\cite{Cucco2022,Barone2024,Sansom2017b}. AgBiI$_4$ predominantly adopts an octahedrally coordinated environment, with spinel-coordinated structures lying slightly above the lowest-energy octahedral phase (Figure~S7). By contrast, CuBiI$_4$ adopts the same spinel-type coordination environment as CuSbI$_4$, with highly distorted corner- and edge-sharing BiI$_6$ octahedra and less distorted CuI$_4$ tetrahedra, as shown in Figure~S6. Overall, CuBiI$_4$ shows a clear preference for spinel-type coordination. In both Bi-based compounds, tetrahedrally coordinated structures are energetically less favorable, with formation energies above 100 meV/atom. Moreover, analogous distortions in AgI$_6$, SbI$_6$, and BiI$_6$ octahedra were also reported in the recent study by Huang et al.~\cite{Huang2026} on the chalcogenide analogue AgBiS$_2$. Overall, the coordination preference is set by the composition, as summarized in Table~\ref{tab:Coord}: octahedral for the Ag-based Sb and Bi compounds, spinel-type for their Cu analogues, and tetrahedral for the In-based compounds. 

\begin{table}
\caption{Summary of the most stable coordination environments for the predicted A$^{+}$B$^{3+}$I$_{4}$ compounds.} 
\label{tab:Coord}
\centering
\begin{tabular}{|c|c|c|c|}
\hline
\diagbox{A$^{+}$}{B$^{3+}$} & Sb & Bi & In \\ \hline
Cu & Spinel & Spinel & Tetrahedral \\ \hline
Ag & Octahedral & Octahedral & Tetrahedral \\ \hline
\end{tabular}
\end{table}

To summarize the structural properties of the ternary compounds investigated in this work, we compare all predicted polymorphs with the experimentally reported structures of CuBiI$_4$, AgBiI$_4$, and AgSbI$_4$. We then identify the unique polymorphs (UPs) that best reproduce the XRD patterns of the experimental structures, marked with “X” in Figure~\ref{fig:formNRG}a. In the case of AgSbI$_4$, the most stable polymorph (p1) reproduces the experimental crystal structure reported by Gray et al.~\cite{Gray2021} with relatively good agreement, yielding a structural similarity score of 0.88. For AgBiI$_4$, the Wyckoff-position-splitting model provides the closest agreement with the experimental XRD pattern, with a similarity score of 0.85. However, the lowest-energy Bi-based polymorph identified in this study lies only a few meV/atom lower in formation energy, suggesting that both configurations are energetically competitive. For CuBiI$_4$, the polymorph most similar to the experimental structure lies approximately 25~meV/atom above the lowest-energy configuration (Figure~\ref{fig:formNRG}a), whereas the most stable polymorph exhibits a low similarity score of 0.22 with the experimental data. These comparisons are summarized in Figure~S5. An uncertainty zone of $\pm$30 meV/atom is shown in Figure~\ref{fig:formNRG}a related to the choice of the DFT functional, following the works of Hautier et al.~\cite{Hautier2012,Filip2018}. Because the lowest formation energies of the Sb- and Bi-based compounds fall within this uncertainty zone, their instability with respect to the binary precursors should be regarded as marginal, whereas the In-based compounds lie at or below its lower edge.

\section{Electronic / Optical properties}
\subsection{Electronic Properties\\}
For AgBiI$_4$, the calculated band gap of the most stable polymorph ($Pbcn-60$) is 2.09 eV, which exceeds the value reported for the WPS-derived model ($Imma-74$) (1.67 eV)\cite{Cucco2022} as well as that reported by Barone et al. (1.80 eV)\cite{Barone2022}. Both of these values are closer to the experimentally estimated band gap of 1.73~eV~\cite{Sansom2017b}. The calculated gap is indirect, with the valence band maximum (VBM) located along the $\Gamma$–Y path and the conduction band minimum (CBM) at X. The CBM is nearly degenerate with the state at $\Gamma$, differing by only 6 meV, which is also observed in the WPS electronic band structure. The projected density of states (PDOS) reveals a similar orbital character to that of the WPS model: the VBM is primarily composed of I-5p states, with a smaller contribution from Ag-4d states, while the CBM is mainly formed by hybridized Bi-6p and I-5p orbitals. The Ag-5s states contribute at higher energies in the conduction band. 

For the most stable CuBiI$_4$ polymorph, which crystallizes in the $P2_1/c$ (No.~14) space group, we calculated an indirect band gap of 1.98 eV. The VBM is located at $\Gamma$, whereas the CBM lies at Y. The conduction-band edge is, however, nearly degenerate with the state at $\Gamma$, with an energy difference of only 15 meV. This calculated value is slightly higher than the 1.80 eV indirect band gap reported by Das et al.~\cite{Biswas2023}. In their study, the experimental structure, originally described in the $Fd\overline{3}m$ (No.~227) space group, was modeled as a random alloy using the special quasirandom structure (SQS)~\cite{Zunger1990} method, yielding a spinel-like model in the $Imm2$ (No.~44) space group. That structural model was able to reproduce the experimental band gap more accurately, which was reported to lie in the range of 1.80-1.84 eV~\cite{Hu2018}. However, neither an XRD pattern nor a structure file has been reported for that model. The PDOS of CuBiI$_4$ reveals a stronger interaction between Cu-3d and I-5p orbitals than in the Ag-based analogue, which might arise from the tetrahedral coordination of the Cu site. The CBM retains a similar orbital character, being primarily composed of Bi-6p and I-5p states and, as in AgBiI$_4$, the metal $s$ states (here Cu-4s) lie at higher energies.

Moving on to the Sb-based materials, our calculations predict an indirect band gap of 1.98~eV for AgSbI$_4$. This value is reasonably close to the 1.80 eV band gap obtained with the HSE06 functional by Gray et al.~\cite{Gray2021}, as well as to the experimental value of 1.92 eV reported in the same study. Additional computational investigations have reported both direct and indirect band gaps for AgSbI$_4$, with values near 2.0~eV~\cite{Khare2024,Bein2023}, in overall agreement with the present results. The most stable AgSbI$_4$ polymorph identified in this work, which also shows good agreement with the experimental structure proposed by Gray et al.~\cite{Gray2021}, exhibits an indirect gap, with the VBM located along the $\Gamma$-A direction and the CBM at Y. Relative to the Bi analogue, the valence and conduction bands are more dispersive, whereas the PDOS indicates essentially the same orbital character as in the corresponding Bi-based phase. For CuSbI$_4$, an indirect band gap is also predicted. The VBM lies along the Y-$\Gamma$ direction and is nearly degenerate with a nearby state, while the CBM is located at Y. In general, the band edges are less dispersive than those of AgSbI$_4$. Since no experimental evidence is currently available for a Cu-Sb iodide phase with 1:1:4 stoichiometry, direct comparison with experiment is not yet possible. The closest experimentally reported composition is Cu$_{0.5}$Ag$_{0.5}$SbI$_4$~\cite{Bein2023}. In that system, the band gap increases from 2.07 eV for AgSbI$_4$ to 2.13 eV for the mixed Cu/Ag composition, indicating that Cu incorporation on the A site tends to increase the band gap.

\begin{figure}[htbp]
\centering
\includegraphics[width=1.0\textwidth]{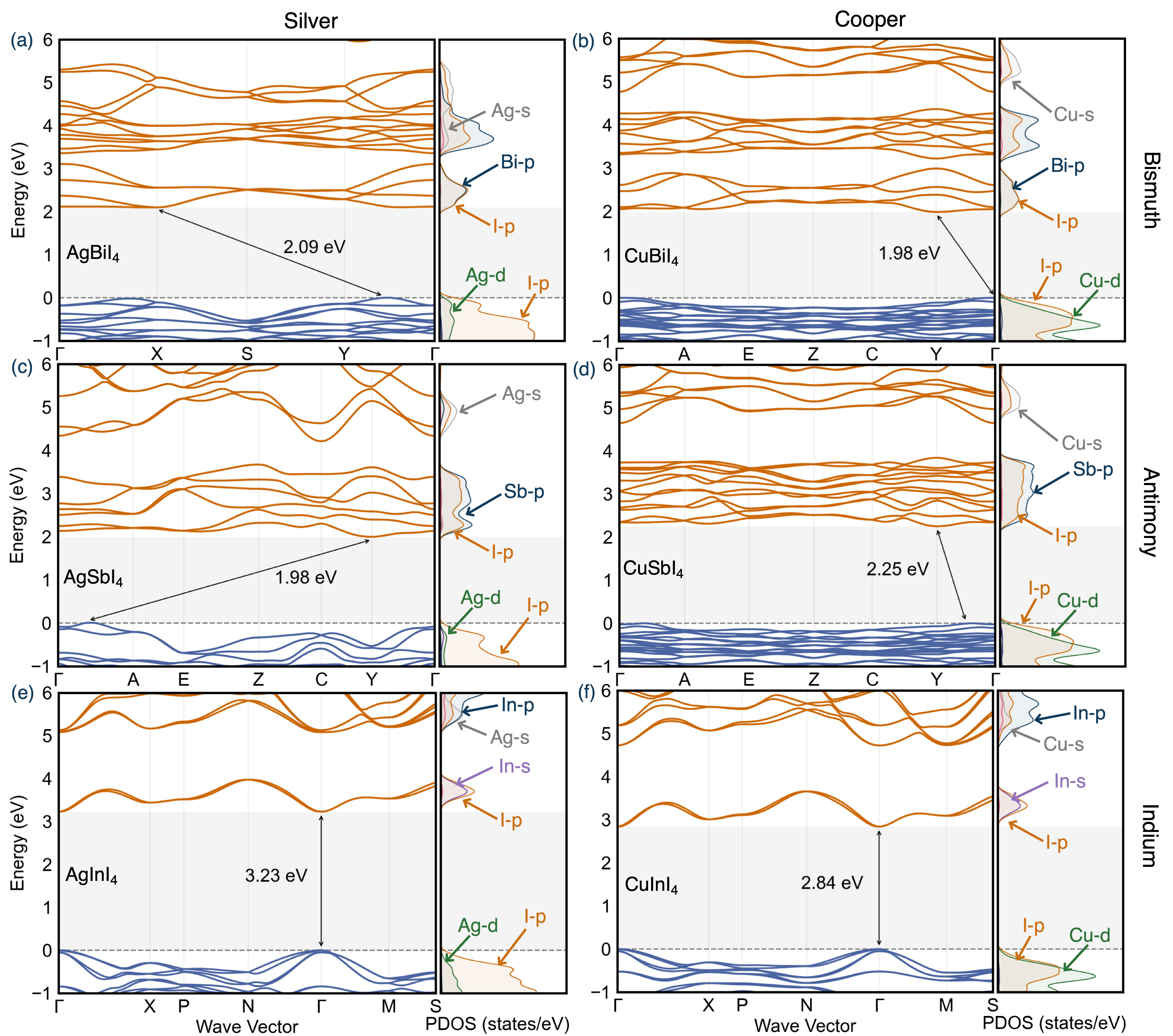}
\caption{Electronic band structures of the investigated ABX$_4$ materials, calculated using the PBEsol functional, alongside the corresponding partial densities of states. The band gaps were scissor-shifted to reproduce the values obtained from the doubly screened hybrid (DSH) functional. The left column shows Ag-based compounds, whereas the right column refers to Cu-based compounds.}
\label{fig:bands}
\end{figure}

The most stable polymorphs of AgInI$_4$ and CuInI$_4$ are predicted to adopt the same tetrahedrally coordinated crystal structure with $I\overline{4}$ symmetry. This common structural motif is reflected in the similar dispersion of the VBM and CBM in the two compounds. For both In-based materials the band gap is direct at $\Gamma$ and the band structures are similar, but with a slightly smaller band gap for CuInI$_4$ (Figure~\ref{fig:bands}e-f). In contrast to the Bi- and Sb-based compounds, the CBM in the In-based systems is primarily composed of hybridized In-5s and I-5p orbitals. This difference originates from the distinct electronic configuration of In$^{3+}$ ([Kr]4d$^{10}$), compared with the ns$^2$ configuration of Bi$^{3+}$ and Sb$^{3+}$. Consistent with this difference in orbital character, both In-based compounds also exhibit a narrower overall conduction-band width than the corresponding Bi- and Sb-based ternary iodides.

\subsection{Optical Properties\\}
\begin{figure}[t]
\centering
\includegraphics[width=0.95\linewidth,height=0.80\textheight,keepaspectratio]{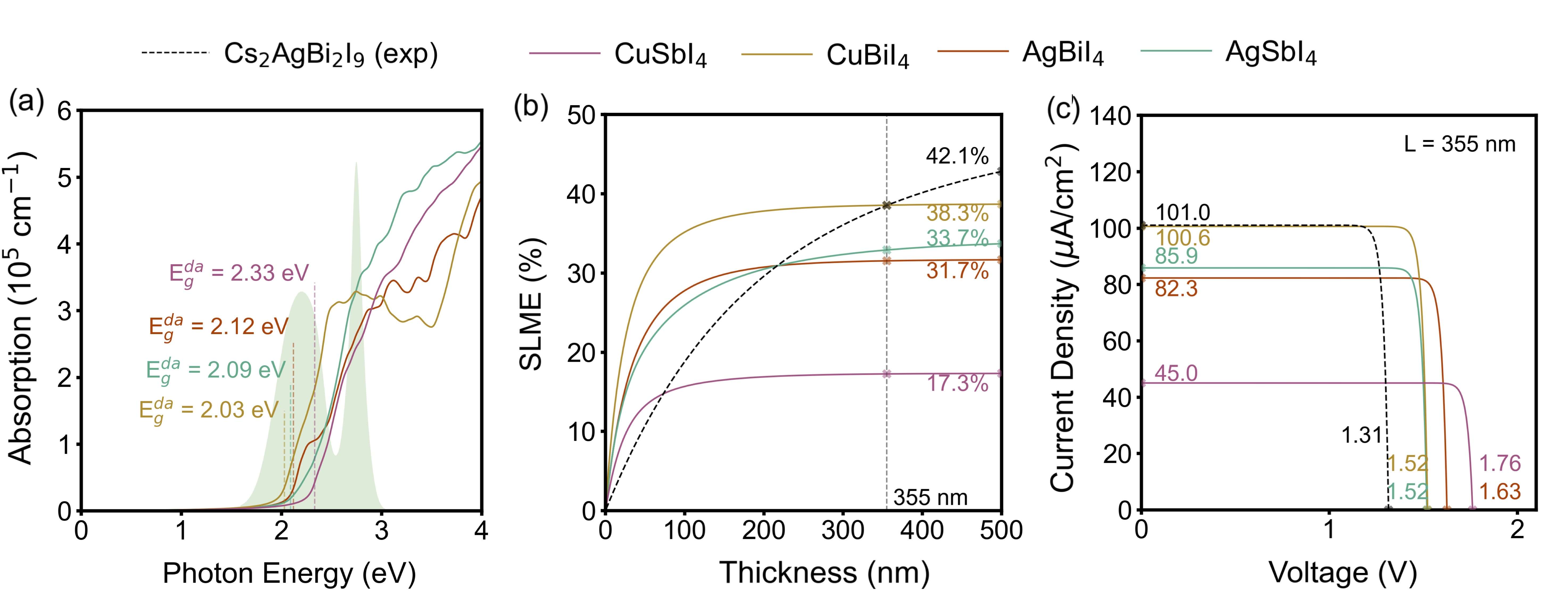}
\caption{(a) Theoretical absorption coefficients and corresponding first dipole-allowed transitions (E$_g^{da}$) for each material. The shaded green area corresponds to the standard LED-B4 spectrum. (b) SLME as a function of absorber thickness under LED illumination for the ABX$_4$ compounds and the reference compound Cs$_2$AgBi$_2$I$_9$, the labels give the values at 500~nm. (c) The corresponding $J$-$V$ curves under indoor conditions for an absorber thickness of 355~nm.}
\label{fig:abspanel}
\end{figure}

Next, we turn to the optical properties of the ternary compounds. The ABX$_4$ PIMs featuring an $ns^2$ lone pair display relatively sharp absorption onsets, resembling the favorable optoelectronic characteristics associated with the Pb$^{2+}$ $6s^2$ electronic configuration in ABX$_3$ lead-halide perovskites~\cite{fabini2020}.  The first dipole-allowed transition in the indirect pnictogen ternary materials occurs at energies slightly above the fundamental band gap. In contrast, the In-based compounds, characterized by a fully occupied $4d^{10}$ shell and the absence of a valence $s^2$ lone pair, exhibit a dipole-allowed transition directly at $\Gamma$, as illustrated in Figures~\ref{fig:abspanel}a and S8a. Despite this, their absorption coefficients are relatively weak in the vicinity of the band edge, even though the transition is allowed by symmetry. Considering the relatively strong absorption exhibited by the lone-pair-containing compounds and their band gaps close to the upper limit of the favorable range for indoor photovoltaic applications (approximately 1.8-2.0~eV)~\cite{Burwell2024,Grandhi2025,lamminen2025,Panda2025} we assessed their theoretical photovoltaic efficiencies under the standard LED-B4 illumination spectrum. The calculated efficiencies were subsequently compared with those of representative materials reported in the literature with comparable band gaps. We initially focus on AgSbI$_4$ and CuBiI$_4$, both presenting calculated band gaps of 1.98~eV.

To place our compounds in context, we compare them with Cs$_2$AgBi$_2$I$_9$~\cite{Vivo2025}, a promising indoor absorber with a band gap of 1.72~eV that reaches a predicted efficiency of $\approx$42\% at an absorber thickness of 500~nm (Figure~\ref{fig:abspanel}b). All investigated ABX$_4$ compounds fall below this reference for thicker films, despite their strong absorption. Their band gaps of $\approx$2.0~eV or larger lie at or beyond the upper end of the range suited to LED illumination, so that a large fraction of the lower-energy photons cannot be absorbed and the short-circuit current density ($J_{\mathrm{sc}}$) is correspondingly lower (Figure~\ref{fig:abspanel}c). The band gap alone does not decide the ranking: CuBiI$_4$ and AgSbI$_4$ share a calculated gap of 1.98~eV, yet AgSbI$_4$ yields a lower $J_{\mathrm{sc}}$ because its radiative recombination fraction is smaller ($f_{r,\mathrm{AgSbI}_4} < f_{r,\mathrm{CuBiI}_4}$). CuBiI$_4$ is the notable exception: its efficiency saturates at an absorber thickness of only $\approx$200~nm and exceeds that of the reference up to $\approx$350~nm (Figure~\ref{fig:abspanel}b), making it attractive where thin absorbers are desirable. These ternary pnictogen iodides also fall short of the reference materials listed in Table~S4: InI ($\approx$53\%, reflecting its occupied 5$s^2$ lone pair, but difficult to stabilize because of the unusual In$^{+}$ state~\cite{Mitzi2018}), Cs$_3$Sb$_2$I$_9$ and its alloy Cs$_3$Sb$_2$Cl$_x$I$_{9-x}$ ($\approx$47-50\%), and BiOI ($\approx$44\%). CuSbI$_4$ is likewise outperformed by Cs$_3$Bi$_2$I$_9$ and (FA)$_3$Bi$_2$I$_9$ of similar band gap. The In-based compounds perform worst ($\approx$1\%), as their wide band gaps are poorly matched to the indoor spectrum despite their sharp, albeit weaker, absorption onsets (Figure~S8). However, their direct band gaps of $\approx$2.8-3.2~eV and the dispersive, $s$-like conduction-band minimum at $\Gamma$ may make them interesting for other applications, for example as transparent charge-transport layers.

\section{Conclusion}
We have explored the configurational phase space of ternary ABI$_4$ iodides (A = Ag, Cu; B = Sb, Bi, In) starting from 80 structure prototypes, a challenging task owing to cation disorder. The preferred coordination environment depends systematically on composition: octahedral for the Ag-based Sb and Bi compounds, spinel-type for their Cu analogues, and tetrahedral for the In-based compounds. Only the In-based compounds are predicted to be stable with respect to their binary precursors; the Sb- and Bi-based compounds lie marginally above them, within the uncertainty of the functional, and none of the predicted lowest-energy polymorphs has been realized experimentally. The lone-pair compounds show strong optical absorption, but their theoretical indoor efficiencies remain modest because of band gaps of about 2~eV, the energetic separation between the band gap and the strongly allowed transitions, and recombination losses. The In-based compounds are poorly matched to indoor illumination, although their direct gaps near 3~eV may be of interest for charge-transport layers. CuBiI$_4$ is a notable exception: its predicted efficiency approaches a plateau at about 200~nm and exceeds that of the quaternary reference Cs$_2$AgBi$_2$I$_9$ for thicknesses up to about 350~nm, suggesting that it may be an overlooked candidate for thin-film indoor photovoltaics that warrants experimental investigation. Although the photovoltaic performance of the investigated ternary PIMs may be constrained by their 1:1:4 stoichiometry, these compounds belong to a broader material family that exhibits considerable compositional flexibility owing to the presence of structural vacancies. Exploring alternative stoichiometric ratios, such as 3:1:6, 2:1:5, and 1:2:7, may therefore provide a pathway toward identifying more suitable and environmentally friendly absorbers for indoor photovoltaic applications. Moreover, compositional alloying represents another promising route for band-gap engineering, potentially enabling a better match between the optical properties of these materials and the spectral distribution of indoor illumination. Finally, we anticipate that these results will guide experimental efforts and alternative synthesis strategies to access the unexplored polymorphs, alloys, and stoichiometries of this material family.

\section{Computational Methods}
\textbf{Structure relaxation and electronic structure.} All calculations were performed with Quantum ESPRESSO~\cite{Giannozzi2009,Giannozzi2017}. The 80 template structures (Table S3) were taken from the Materials Project database~\cite{Jain2013} and fully relaxed (atomic positions and cell) with the PBEsol functional and scalar-relativistic, norm-conserving PseudoDojo pseudopotentials~\cite{VanSetten2018}. Plane-wave cutoffs of 90~Ry (wavefunctions) and 360~Ry (charge density) were used, together with unshifted $k$-point grids chosen according to cell size (from $4\times4\times4$ for cells with more than 24 atoms to $16\times16\times16$ for cells with fewer than 12 atoms). Forces and total energies were converged to $10^{-4}$~Ry/Bohr and $10^{-6}$~Ry, and the pressure to 0.5~kbar. Band structures were computed with fully relativistic, norm-conserving PBEsol pseudopotentials to include spin-orbit coupling, and the PBEsol band gaps were scissor-shifted to the values obtained with a doubly screened dielectric-dependent hybrid (DSH) functional~\cite{Garba2025}, whose parameters are given in the Supporting Information.

\textbf{Structural classification and stability.} X-ray diffraction patterns were calculated for all relaxed polymorphs. Pairwise similarity was quantified with the Pearson correlation coefficient $R$~\cite{Pearson1895,Virtanen2020}, and agglomerative hierarchical clustering of the distance matrix $d = 1 - R$ was carried out with the unweighted pair group method with arithmetic mean~\cite{Sokal1958} as implemented in scikit-learn~\cite{Pedregosa2011}. The dendrogram was cut at $t = 0.07$ ($R \geq 0.93$), and each cluster was taken as one unique polymorph. Stability was assessed from the formation energy with respect to the binary iodides, $\Delta H$, defined in the Results and Discussion section.

\textbf{Optical absorption and photovoltaic limits.} Optical absorption was computed with the YAMBO code~\cite{Sangalli2019} in the random phase approximation, including local-field effects and spin-orbit coupling, with cutoffs of 16~Ry (plane-wave basis) and 4~Ry (response function), a broadening of 0.05~eV, and the electric field along [1,1,1] to average over the Cartesian directions. SLME values were evaluated from the computed absorption coefficients for a given absorber thickness, following Peng et al.~\cite{Peng2021}, under the standard solar spectrum and the LED-B4 indoor spectrum~\cite{CIE}. The efficiencies are theoretical upper limits and not measured device values. Further computational parameters are given in the Supporting Information.

\medskip
\textbf{Acknowledgements}\par
We thank Dr. I. B. Garba for the band gap calculations using the DSH method. C.T., M.K. and G.V. acknowledge the Agence Nationale de la Recherche through the CPJ program, the SURFIN project (ANR-23-CE09-0001), the ALSATIAN project (ANR-23-CE50-0030), and, under the France 2030 programme, the MINOTAURE project (ANR-22-PETA-0015). 
Access to the HPC resources of TGCC was obtained under the allocation 2025-A0190907682 made by GENCI.
We also acknowledge the EuroHPC Joint Undertaking for awarding project 465002659 access to the LUMI supercomputer, hosted by CSC (Finland) and the LUMI consortium through the EuroHPC Regular Access call.

\medskip
\textbf{Author contributions}\par
All authors participated in the preparation of the manuscript.

The authors declare no competing financial interest.

\medskip
\textbf{Data Availability Statement} \par 
The data that support the findings of this study are openly available in Materials Cloud at [DOI to be added].

\medskip
{\bf References\\}
\bibliographystyle{naturemag}
\bibliography{ref.bib}

\end{document}